# Toward Refined Geometric Criteria for Arginine–Tyrosine Cation–π Interactions: A Quantum-Informed One-Class Modeling Approach

Mahnaz Rezaei,[*1] Hossein Fazli,[2] Hamid Abdollahi[1]

*[1]Department of Chemistry, Institute for Advanced Studies in Basic Sciences, Zanjan 45137-66731, Iran*

*[2]Department of Physics, Institute for Advanced Studies in Basic Sciences, Zanjan 45137-66731, Iran*

*Corresponding author: m.rezaei@iasbs.ac.ir

# ABSTRACT

Cation–π interactions are important noncovalent forces in proteins, but the reliability of conventional geometric criteria for their identification remains uncertain. We examined arginine–tyrosine pairs from high-quality, nonredundant protein structures satisfying common geometric thresholds. Clustering guided representative selection for DFT-SAPT, QTAIM, NCI, ESP, and NBO analyses.

Local geometric descriptors were developed to capture features associated with cation–π character. QTAIM showed that only a subset of geometrically selected pairs exhibits dominant cation–π stabilization, with competing interactions often contributing substantially. Correlations with energetic and topological properties informed refined geometric criteria.

The descriptors were subsequently used in a nonconventional, quantum-informed application of data-driven soft independent modeling of class analogy (DD-SIMCA). Rather than modeling the natural variation of an experimentally sampled authentication class, the target class was defined by theoretically characterized N···C pairs satisfying the QTAIM-based topological criterion. The one-class model was designed to map the low-dimensional geometric acceptance domain represented by these target pairs within the investigated configuration space.

A two-PC model explained over 95% of the variance in the target calibration data. It accepted all five external target pairs from five parent structures not used for calibration (5/5) and rejected 261 of 337 non-target pairs, yielding an object-level specificity of 77.4% and a false-acceptance rate of 22.6% within the investigated domain. Given the limited number of external target pairs, these findings are interpreted as a proof of concept for translating quantum-chemical reference assignments into a geometry-based one-class acceptance domain, rather than as a statistically conclusive estimate of population-level sensitivity.

# 1. Introduction

Noncovalent interactions govern a wide range of biological processes and are fundamental to the structure, stability, and function of biological macromolecules [1, 2]. Among these interactions, cation–π interactions [3-5], formed between positively charged species and aromatic π systems, play important roles in protein structure and stability [6-8], molecular recognition [4], catalysis [9, 10], supramolecular assembly [11], and drug design [10].

Although the importance of cation–π interactions is well established, their characterization in biological systems remains challenging. Nuclear magnetic resonance spectroscopy has been widely used to identify and investigate cation–π interactions [12, 13]. Mass spectrometry has also provided an effective approach for studying the dissociation energies and interaction strengths of cation–π systems [13]. In protein systems, mutational analysis and progressive fluorination have been employed to probe the strength and electrostatic contribution of cation–π interactions [14, 15]. However, experimental characterization can be complicated by structural perturbations associated with commonly used mutational approaches [14].

Consequently, computational approaches play an important role in the identification and characterization of cation–π interactions. Several computational tools, including Arpeggio [16], RING 2.0 [17], PLIP [18], Protein Explorer [19, 20], PIC [21], CAPTURE [5], CAD [22], and CIPDB [13], have been developed for this purpose. Most of these approaches identify candidate cation–π interactions primarily on the basis of geometric criteria, such as cation–aromatic distances and orientation-dependent parameters. CAPTURE represents an important exception, as it combines geometric identification of candidate cation–π interactions with an energetic assessment based on electrostatic and van der Waals terms using a force-field-based approach [5].

Several studies have investigated the energetics of cation–aromatic pairs using quantum-mechanical calculations, including interactions of cationic amino acid residues with aromatic amino acids or ligands, as well as interactions of inorganic and ammonium-based cations with aromatic species [23-31]. Several of these studies have further employed symmetry-adapted perturbation theory (SAPT) to decompose the interaction energies of these pairs into electrostatic, induction, dispersion, and exchange components, providing insight into their physical origins [23, 27, 28].

More recently, Calinsky and Levy re-evaluated the geometries and energetics of pairwise interactions involving the aromatic amino acids phenylalanine, tyrosine, and tryptophan and the cationic amino acids arginine and lysine using quantum-mechanical calculations [32]. Their analysis also relied on previously reported geometric criteria for identifying and assigning different types of aromatic interactions, together with energetic considerations. The pair geometries were optimized and their binding energies evaluated using quantum-chemical calculations with the conductor-like polarizable continuum model to implicitly account for the aqueous solvent environment. In a subsequent study, they quantified the geometries and energetics of pairwise interactions involving histidine at varying pH levels using quantum-mechanical calculations [33]. These studies highlight the value of quantum-mechanical calculations for characterizing the energetics and structural features of cation–aromatic pairs in protein systems.

However, the interaction energy of a molecular pair should be distinguished from the energetic contribution of a specific interaction motif.

In protein environments, multiple noncovalent interactions may coexist within the same molecular pair. This issue is illustrated by quantum-chemical analyses of aromatic amino acid–guanidinium complexes, in which density functional theory (DFT) combined with the quantum theory of atoms in molecules (QTAIM) identified both cation–π and hydrogen-bond interactions within the same molecular pairs [25]. Thus, a favorable interaction energy for a cation–aromatic pair selected according to established geometric criteria for cation–π interactions does not necessarily mean that the stabilization arises only from the cation–π interaction. Moreover, an experimental study showed that increasing the electron richness of an aromatic residue can strengthen cation–π interactions and increase binding affinity in a protein system [34]. This raises an important issue: whether the electron density topology of an energetically favorable motif identified in a protein structure supports its assignment as a cation–π interaction, and which other interaction motifs contribute to its stabilization. Despite extensive studies of cation–π geometries and energetics, the relationship between geometric assignment, interaction energy, and electron density topology has not been systematically examined for protein residue pairs. Here, we address this issue by examining the arginine–tyrosine (Arg–Tyr) pairs as representative cation–aromatic pairs. A nonredundant dataset of high-quality protein structures was analyzed to identify Arg–Tyr pairs satisfying previously reported geometric criteria for cation–π interactions [13, 32]. Clustering was used to group pairs with similar geometric characteristics and select representative pairs for examination. The resulting representative pairs were characterized using DFT-SAPT in combination with QTAIM [35], noncovalent interaction (NCI) [36, 37], electrostatic potential (ESP) [38], and natural bond orbital (NBO) [39]analyses, providing information on the interaction energies, electron density topology, electrostatic potential, and charge transfer in these pairs. Beyond the geometric criteria established in the literature for identifying cation–π interactions, we examined whether the identified Arg–Tyr pairs exhibit electronic characteristics consistent with a cation–π interaction, based on the topological analysis of electron density within the framework of QTAIM, and whether other intermolecular interaction motifs are also present within the same pair.

Based on the observed topological characteristics, local geometric descriptors were subsequently introduced to identify preferred geometric ranges associated with the cation–$\pi$ interaction. N···C pairs that did not satisfy these local descriptors were further examined using the gradient vector field of the electron density to assess whether their apparent geometric cation–$\pi$ character was supported by the underlying electron density topology. By integrating structural classification, energy decomposition, electron density topology, and local geometric descriptors, this study provides a systematic assessment of the relationship between local geometric descriptors and the energetic, electronic, and topological characteristics of Arg–Tyr pairs. These findings further motivated the use of a machine-learning framework to determine whether the identified local geometric descriptors can predict cation–$\pi$ interaction candidates.

A data-driven soft independent modeling of class analogy (DD-SIMCA) [40-42] is therefore developed using the local geometric descriptors to define the geometric region characteristic of the target interactions and to screen candidate Arg-Tyr pairs based on their local geometry. The quantum-chemical and topological analyses were used to establish and validate the target class, while the final prediction was based solely on the geometric descriptors.

DD-SIMCA is commonly applied to authentication problems in which the target class is modeled from independent experimental samples representing the natural variation of an authentic population. Its role in the present study is different. Here, the target objects are theoretically characterized local configurations derived from representative parent structures deliberately selected to span the geometric diversity of the screened candidate domain. DD-SIMCA is therefore used as a quantum-informed one-class domain model that translates computational reference assignments into a geometry-based acceptance region. To our knowledge, this represents a novel application of DD-SIMCA to the characterization of a noncovalent-interaction domain defined by quantum-chemical analysis.

While existing computational tools primarily identify candidate cation–π interactions based on predefined geometric, and force-field studies focus [43] on improving their energetic representation for molecular simulations, recent machine-learning approaches incorporate cation–π interactions into broader protein–protein [44] or protein–ligand prediction [45-47] applications. In contrast, the present study specifically examines whether geometrically selected Arg–Tyr pairs exhibit electron-density topological features consistent with cation–π interactions. The resulting topological evidence is then used to derive local geometric descriptors and develop a one-class machine-learning model for identifying Arg–Tyr pairs based on their local geometry.

The resulting framework provides a quantum-informed basis for identifying Arg–Tyr cation–π interactions in protein structures, particularly in cases where geometric criteria reported in the literature may not be sufficient to distinguish configurations supported by electron-density topology. Reliable identification of these interactions is important for assessing their contributions to protein structure, stability, and molecular recognition. Furthermore, by defining the local geometric region associated with cation–π interactions, the proposed framework may provide structural guidance for probing or modulating these interactions in further theoretical and experimental studies. An overview of the computational workflow employed in this study is presented in Fig. 1.

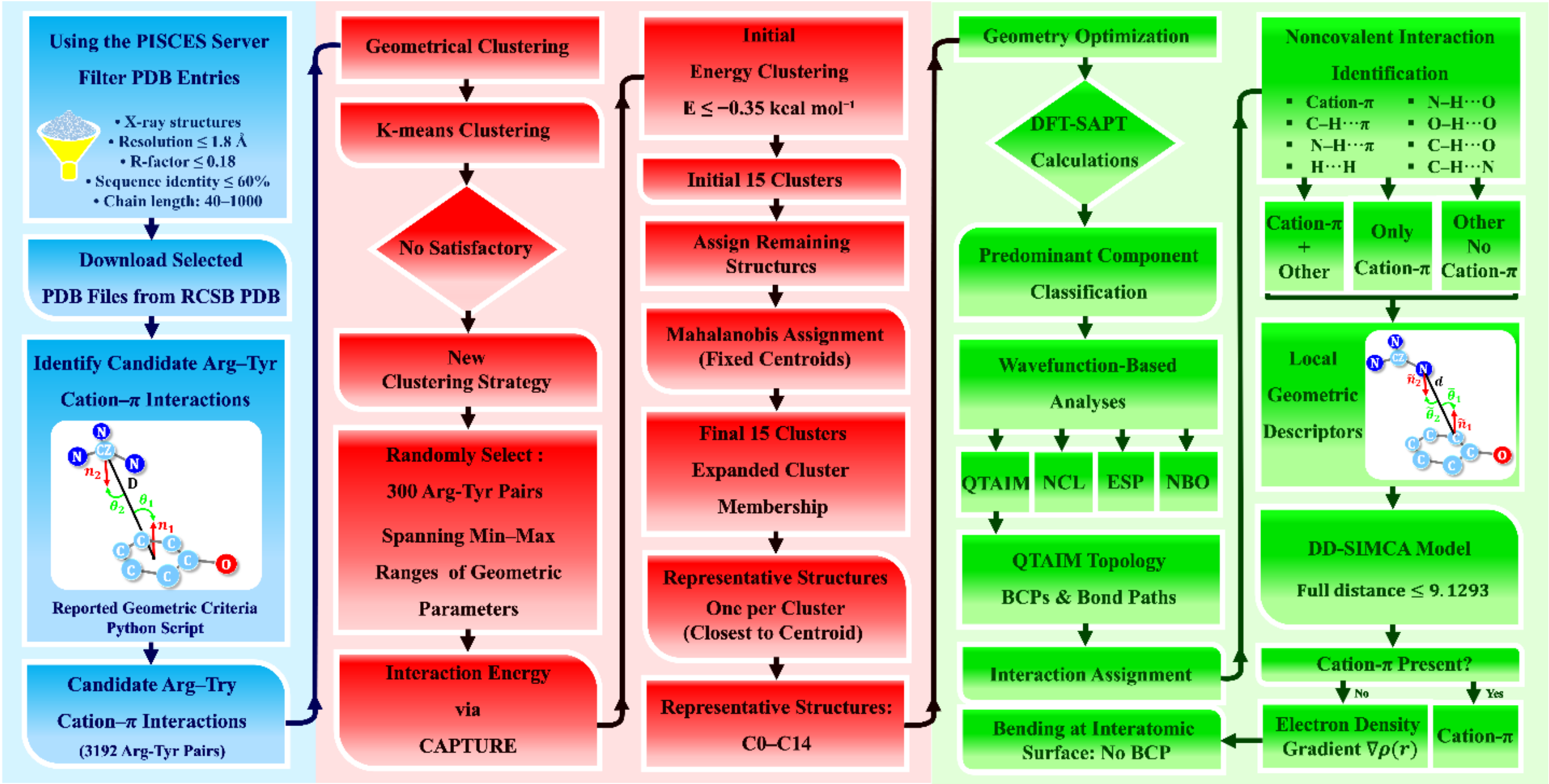

**Fig. 1.** Schematic overview of the computational workflow employed in this study, including filtering of the protein structure dataset, identification of candidate pairs based on geometric criteria, energy-based clustering, assignment of the remaining structures, selection of representative structures, subsequent quantum-chemical calculations, and DD-SIMCA modeling.

## 2. Methods

### *2.1 Dataset filtering*

A filtered dataset of protein structures was assembled using PISCES [48] based on the following criteria: resolution ≤ 1.8 Å, R-factor ≤ 0.18, chain length between 40 and 10000 residues, and sequence identity ≤ 60%. The resulting protein data bank (PDB) list was subsequently used to download the corresponding structures from the RCSB PDB [49]. Arg and Tyr were considered as the cationic and aromatic residues, respectively, and Arg–Tyr pairs were identified using a python script based on previously reported geometric criteria [13, 32] for cation–π interactions.

For each pair, the intermolecular separation D was defined as the distance between the center of positive charge (CZ) of Arg and the centroid of the Tyr aromatic ring. The relative orientation of Arg with respect to Tyr was further characterized by two angular parameters, $\theta_1$ and $\theta_2$. Specifically, $\theta_1$ denotes the angle between the normal vector ($n_1$) to the Tyr aromatic ring plane and the vector connecting the Arg CZ atom to the Tyr ring centroid, whereas $\theta_2$ denotes the angle between the normal vector ($n_2$) to the guanidinium plane of Arg and the same connecting vector (see Fig. 2(a)).

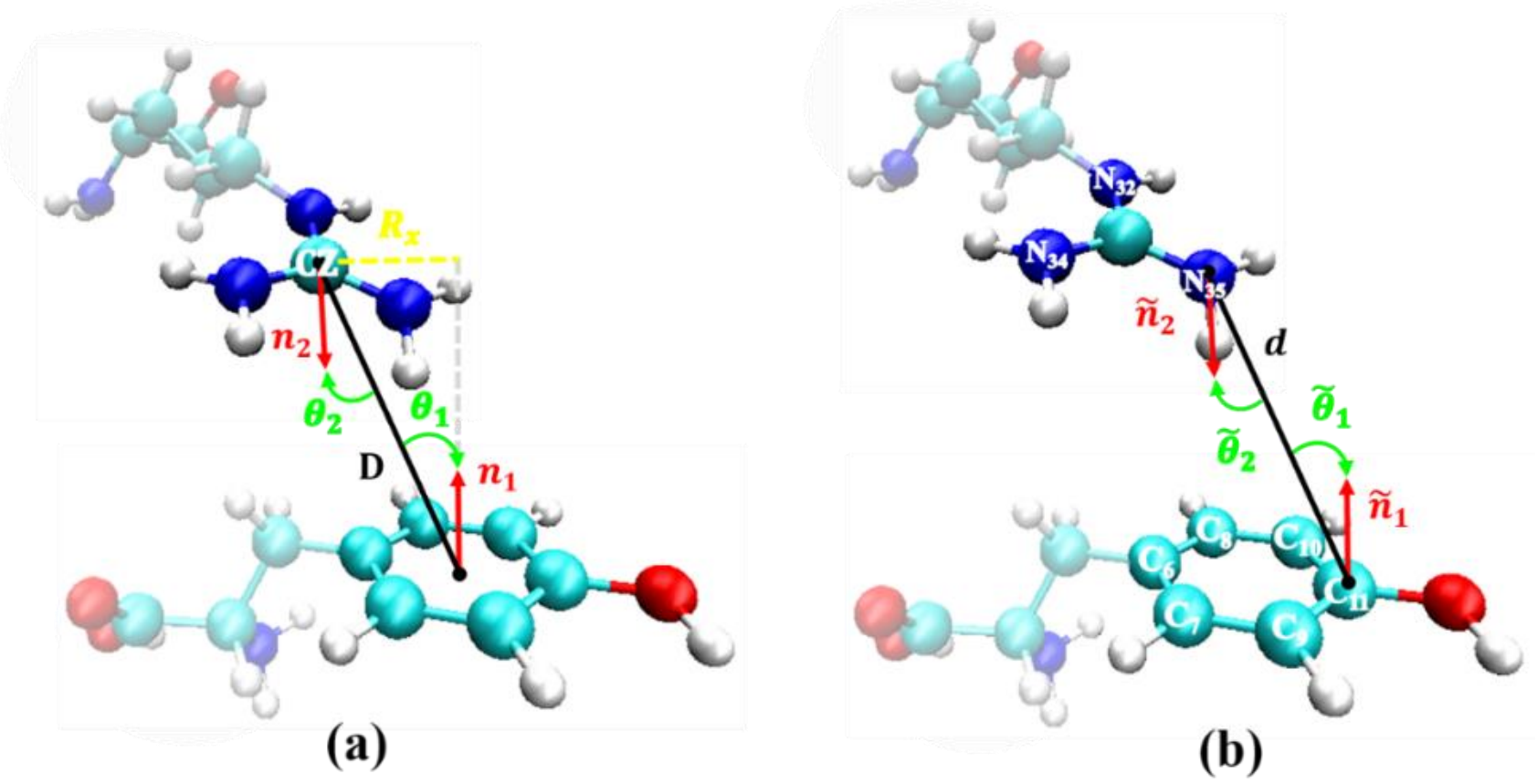

**Fig. 2.** (a) Geometric parameters used to identify cation–π interactions: D, the distance between the carbon atom (CZ) of the guanidinium group and the centroid of the Tyr aromatic ring; $\theta_1$, the angle between the normal vector ($n_1$) of the Tyr aromatic ring and the D vector; $\theta_2$, the angle between the normal vector ($n_2$) of the guanidinium plane and the D vector; and $R_x$, the projection of onto the plane of the Tyr aromatic ring. (b) Definition of the local geometric descriptors. $d$ denotes the N···C distance, while $\tilde{\theta}_1$, and $\tilde{\theta}_2$ are the angles between the *d* vector and the local normal vectors defined at the carbon atoms ($\tilde{n}_1$) of the aromatic ring ($C_6$–$C_{11}$) and the nitrogen atoms ($\tilde{n}_2$) of the guanidinium group ($N_{32}$, $N_{34}$, and $N_{35}$), respectively. For clarity, the $N_{35}$···$C_{11}$ pair is shown as a representative example.

To identify candidate cation–π contacts, pairs satisfying, $\mathrm{D} \leq 6$ Å, $R_x \leq 2.3$ Å, and $\theta_1 \leq 40^\circ$ were retained. Here, $R_x$ represents the projection of D onto the plane of the aromatic ring. These geometric criteria were used to identify candidate Arg-Tyr pairs for subsequent quantum-chemical calculations. Application of these criteria resulted in 3192 Arg-Tyr pairs.

Clustering was used to group the identified Arg–Tyr pairs based on the similarity of their geometric characteristics. However, conventional K-means clustering based solely on the geometric parameters did not produce clusters with sufficiently similar geometric characteristics; even the highest silhouette score, obtained for two clusters, did not result in satisfactory clustering (see Fig. S1). Therefore, a new clustering strategy was developed. First, the interaction energies were estimated for a selected subset of pairs using the CAPTURE program [5]. The selected subset was chosen to span the range of geometric parameters observed in the full dataset. For the initial energy-based clustering, only the electrostatic energy component was considered, using a threshold of 0.35 kcal mol-1. This yielded fifteen initial clusters (Fig. S2).

Subsequently, the remaining pairs were statistically assigned to these fifteen predefined clusters using the Mahalanobis distance [50], while keeping the cluster centroids fixed. For each remaining pair, the Mahalanobis distance to each cluster was calculated based on the three geometric parameters D, $\theta_1$, and $\theta_2$. The Mahalanobis distance was calculated as:

$$D_M = \sqrt{\Sigma^{-1}(x-\mu)^T(x-\mu)}, \tag{1}$$

where $x$ denotes the vector of geometric parameters for the pair being assigned, $\mu$ denotes the centroid of the cluster, $\Sigma$ is the corresponding covariance matrix, and $T$ denotes the transpose operation. Each remaining Arg-Tyr pair was assigned to the cluster with the smallest Mahalanobis distance. This statistical assignment resulted in fifteen final clusters covering the full dataset. Fig. 3 shows the resulting clusters together with the pairs assigned to each cluster, while Fig. S3 reports the number of members in each cluster.

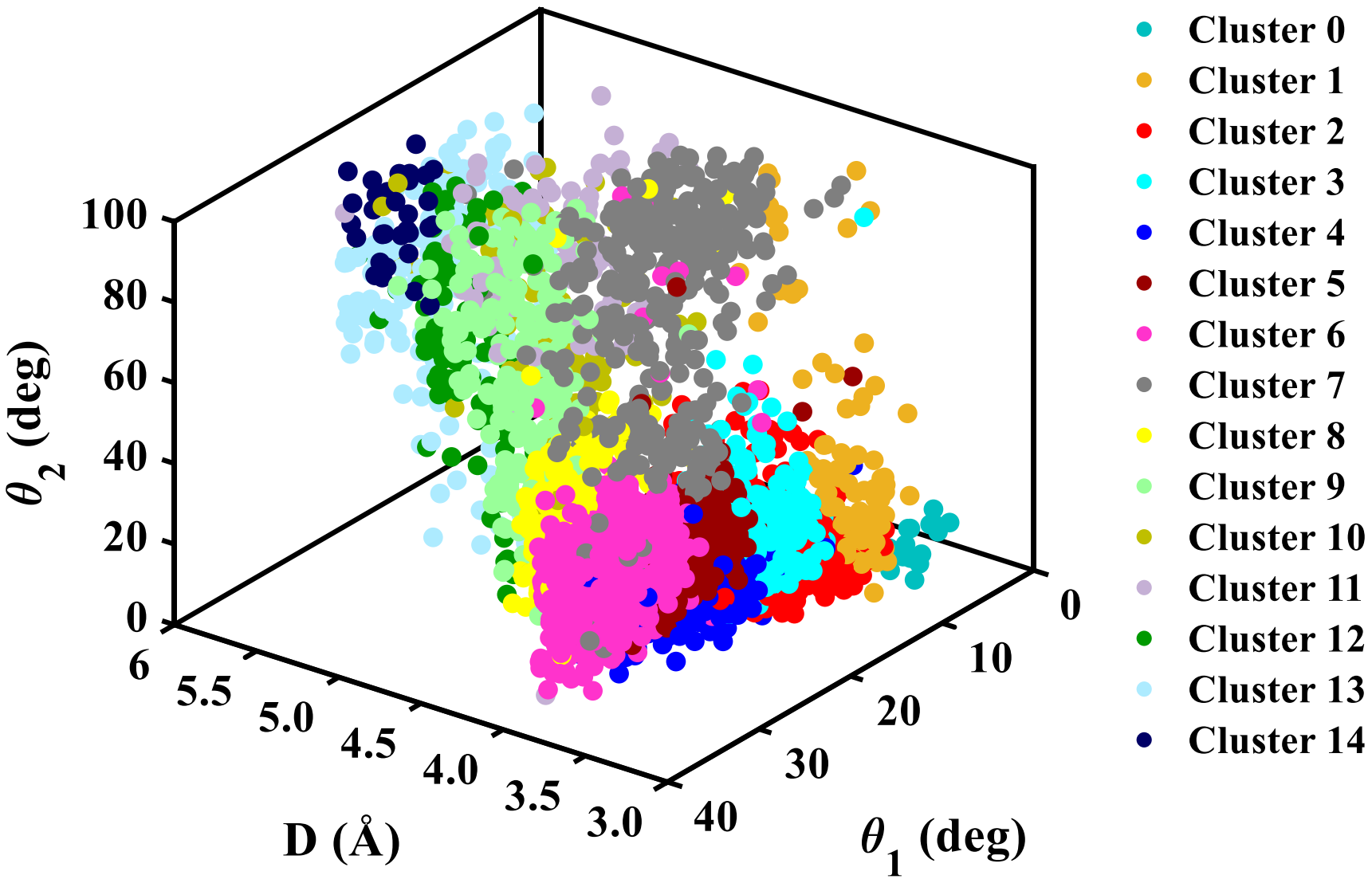

**Fig. 3.** Distribution of the clusters and their members in the space defined by the three geometric parameters: D, $\theta_1$, and $\theta_2$. D, the distance between the carbon atom (CZ) of the guanidinium group and the centroid of the Tyr aromatic ring; $\theta_1$, the angle between the normal vector of the Tyr aromatic ring and the D vector; $\theta_2$, the angle between the normal vector of the guanidinium plane and the same vector.

One representative Arg–Tyr pair was selected from each final cluster as the pair closest to its corresponding cluster centroid. The selected pairs were chosen as representative structures and labeled C0–C14 according to their cluster assignments; thus, C0 denotes the structure selected from Cluster 0, C1 from Cluster 1, and so forth through C14 from Cluster 14. Throughout the remainder of this work, *structure* refers to these fifteen selected representative structures unless otherwise specified.

## *2.2 Quantum-chemical calculations and wavefunction analysis*

The representative structures were geometry optimized using DFT as implemented in the ORCA 6.0.1 program package [51]. Geometry optimizations were carried out using the B3LYP hybrid exchange–correlation functional [52, 53], and the aug-cc-pVTZ basis set [54-57]. Empirical dispersion effects were also included using the DFT-D4 correction [58, 59].

The interaction energies and their individual physical components were evaluated using DFT-SAPT [60, 61] implemented in the Psi4 program package [62]. The calculations employed the PBE0 hybrid functional [63] together with the GRAC (gradient-regulated asymptotic correction) scheme [64], which ensures the correct asymptotic behavior of intermolecular interactions at long range.

Finally, a series of wavefunction-based analyses was performed to characterize the nature of the intermolecular interactions in the representative structure. QTAIM [35], NCI analysis based on the reduced density gradient (RDG) method [36], and ESP [38] analyses were carried out using the Multiwfn program [65]. In addition, NBO [39] analysis was performed using the NBO 6.0 program [66] to investigate charge transfer and donor–acceptor interactions. Detailed descriptions are provided in Section S1.2.

### *2.3 DD-SIMCA modeling*

DD-SIMCA is a principal component analysis (PCA)-based one-class classifier. A one-class classifier models the characteristic variation of a predefined target class and constructs an acceptance region around that class. Unlike conventional two-class discriminant models, DD-SIMCA does not require the non-target objects to form a single homogeneous or fully characterized class. Instead, a new object is assessed according to its conformity with a PCA model developed exclusively from representative target-class objects [40-42]. The DD-SIMCA models were implemented in python using the ddsimca package [42]. In the DD-SIMCA acceptance plots, the score and orthogonal distances are displayed as $\log\left(1+\frac{h_i}{h_0}\right)$ and $\log(1+v_i/v_0)$, respectively. Here, $h_i$ and $v_i$ denote the score and orthogonal distances of object $i$, respectively, while $h_0$ and $v_0$ are the corresponding scale parameters. The inner boundary represents the target-class acceptance limit, whereas the outer boundary represents the outlier limit. Thus, the acceptance plot provides a graphical representation of the conformity of each object to the target-class model based on its score and orthogonal distances.

The score and orthogonal distances are scaled using their corresponding scale parameters, $h_0$ and $v_0$, respectively. These scaled distances are then combined into a single full distance (FD) [67], which provides an overall measure of the conformity of each object to the target-class model. Detailed descriptions are provided in Section S1.3.

## 3. Results and discussion

From an initial ensemble of 3192 Arg–Tyr geometries, fifteen clusters were first obtained by clustering. One representative structure was then selected from each cluster, labeled C0–C14, and geometry-optimized at the DFT level in the gas phase.

Interaction energies of the optimized structures were evaluated and decomposed with DFT-SAPT to quantify the relative electrostatic, induction, dispersion, and exchange contributions. Complementary QTAIM, NCI, ESP, and NBO analyses were performed to interpret these energy components and to characterize the underlying electronic features of the structures. These results provide a basis for refined geometric criteria of Arg–Tyr cation–π interactions.

### *3.1 DFT-SAPT decomposition analysis*

The fifteen representative structures (C0–C14) selected from the final clusters were first subjected to DFT geometry optimization. The resulting optimized structures were subsequently used for the DFT-SAPT calculations. Gas phase DFT-SAPT calculations were performed for structures C0–C14. The interaction energy ($E_{\mathrm{int}}$) was decomposed into electrostatic, induction, dispersion, and exchange components to characterize the physical contributions to the intermolecular interactions (Eq. (S3)). These components are represented by $E_{\mathrm{elec}}$, $E_{\mathrm{ind}}$, $E_{\mathrm{disp}}^{\mathrm{CBS}}$, and $E_{\mathrm{ex}}$, respectively, where $E_{\mathrm{disp}}^{\mathrm{CBS}}$ denotes the dispersion energy extrapolated to the complete-basis-set (CBS) limit. The details of the CBS extrapolation are provided in Section S1.1. Fig. 4 presents the calculated energy components for structures C0–C14.

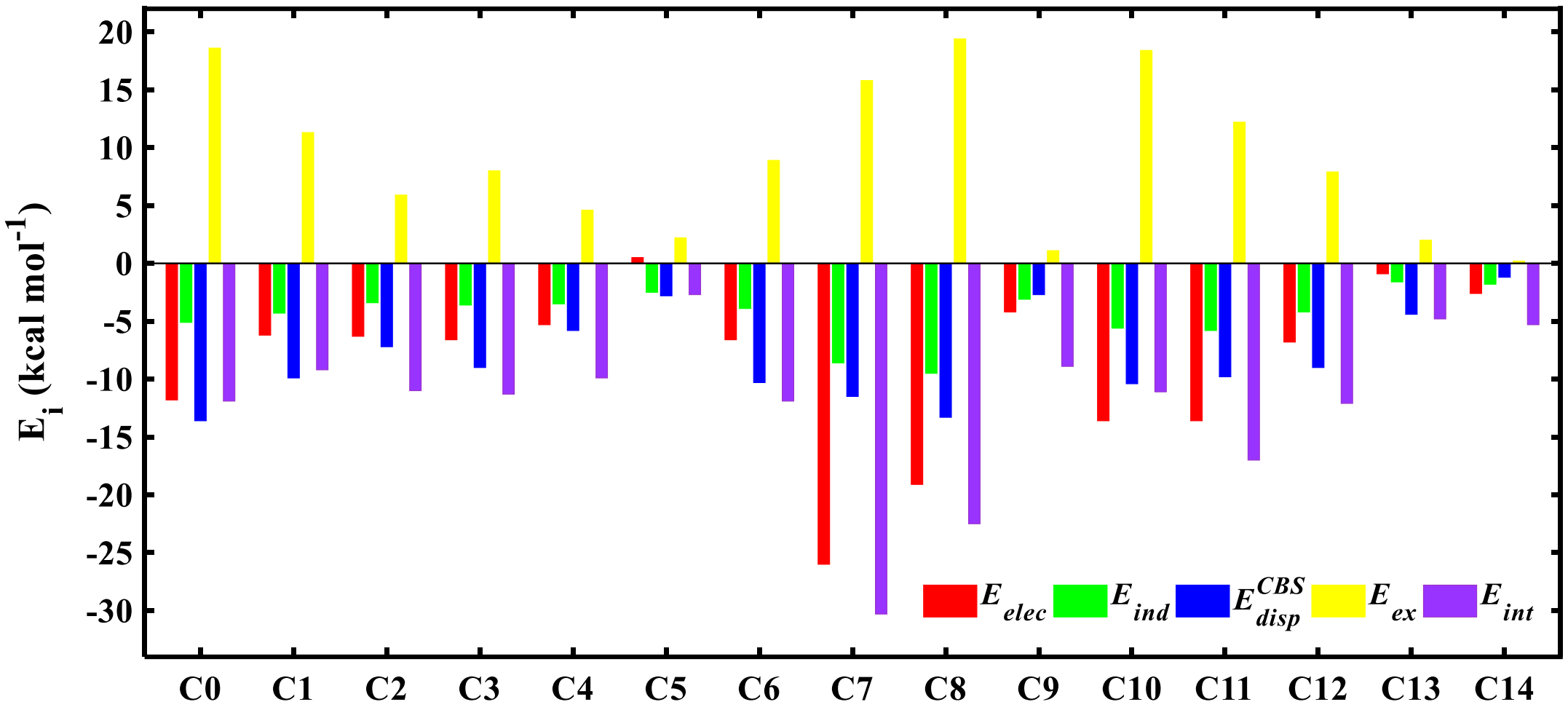

**Fig. 4.** DFT-SAPT decomposition of the interaction energy ($E_{\text{int}}$) into electrostatic ($E_{\text{elec}}$), induction ($E_{\text{ind}}$), dispersion ($E_{\text{disp}}^{\text{CBS}}$), and exchange ($E_{\text{ex}}$) contributions for structures C0–C14. Here, $E_{\text{i}}$ denotes $E_{\text{elec}}$, $E_{\text{ind}}$, $E_{\text{disp}}^{\text{CBS}}$, $E_{\text{ex}}$ or $E_{\text{int}}$.

Also, analysis of the DFT-SAPT energy components shows that the electrostatic contribution is attractive for all structures except C5. The induction and dispersion components are also attractive for all structures, while the exchange term represents the repulsive contribution in every case. Therefore, the stability of these structures results from the dominant contribution of the attractive components relative to the exchange term.

To better understand the physical origin of the interactions, it is useful to determine the relative importance of the attractive components contributing to stabilization. In energy decomposition analyses of noncovalent interactions, the interaction character is commonly discussed in terms of the relative contributions of the attractive energy components. In previous studies [23, 68], this characterization has been performed through pairwise comparisons between electrostatic and dispersion contributions, often using energy ratios such as $E_{\text{disp}}/E_{\text{elec}}$, to distinguish electrostatic-, dispersion-, or mixed interactions. Although such an approach provides useful information on the relative roles of electrostatic and dispersion interactions, it does not clearly account for induction as a third attractive contribution.

This consideration is particularly relevant to the present cation–π systems, where induction may also contribute appreciably to the attractive stabilization. Emamian et al. calculated the relative contributions of the SAPT-derived electrostatic, induction, dispersion, and exchange components and showed that induction can make a substantial contribution to the stabilization of charged complexes [69]. Their analysis therefore motivates consideration of all three attractive contributions simultaneously.

To obtain a more comprehensive description, the electrostatic, induction, and dispersion terms were expressed as relative percentage contributions by normalizing the absolute value of each attractive component with respect to the sum of all three attractive contributions:

$$\%E_j = \frac{|E_j|}{|E_{\text{elec}}|+|E_{\text{ind}}|+|E_{\text{disp}}^{\text{CBS}}|}, \tag{1}$$

where $E_j$ denotes $E_{\text{elec}}$, $E_{\text{ind}}$, or $E_{\text{disp}}^{\text{CBS}}$. The dispersion term $E_{\text{disp}}^{\text{CBS}}$ corresponds to the dispersion energy extrapolated to the CBS limit. The exchange term was excluded from this normalization because it is intrinsically repulsive. Because the three attractive contributions are normalized to 100%, equal participation of electrostatic, induction, and dispersion interactions corresponds to approximately 33.3% for each component. This value was therefore used as an equal-contribution reference, rather than as an absolute threshold for dominance. The relative deviations from this reference were used to assess the predominant stabilization mechanism. Structures in which one attractive component showed a substantially larger relative contribution than the others were characterized as having a predominantly electrostatic, induction, or dispersion contribution, respectively. When two attractive components showed comparable and substantially larger contributions than the third, the interaction was described as mixed. As shown in Fig. 5, several structures exhibit a predominantly electrostatic contribution (e.g., C7–C11 and C14) or a predominantly dispersion contribution (e.g., C1, C3, C6, C12, and C13), as their respective contributions are substantially larger than the other attractive components. Structures such as C0, C2, and C4 display comparable electrostatic and dispersion contributions, both substantially larger than the induction contribution, indicating mixed electrostatic–dispersion stabilization. In contrast, C5 exhibits a markedly reduced electrostatic contribution, with induction and dispersion providing the larger contributions, highlighting the diverse relative contributions of the attractive components across the studied structures.

The variation in the relative contributions of the attractive components, including predominantly electrostatic, predominantly dispersion, mixed electrostatic–dispersion, and mixed dispersion–induction contributions, reflects the variety of geometries among the studied structures.

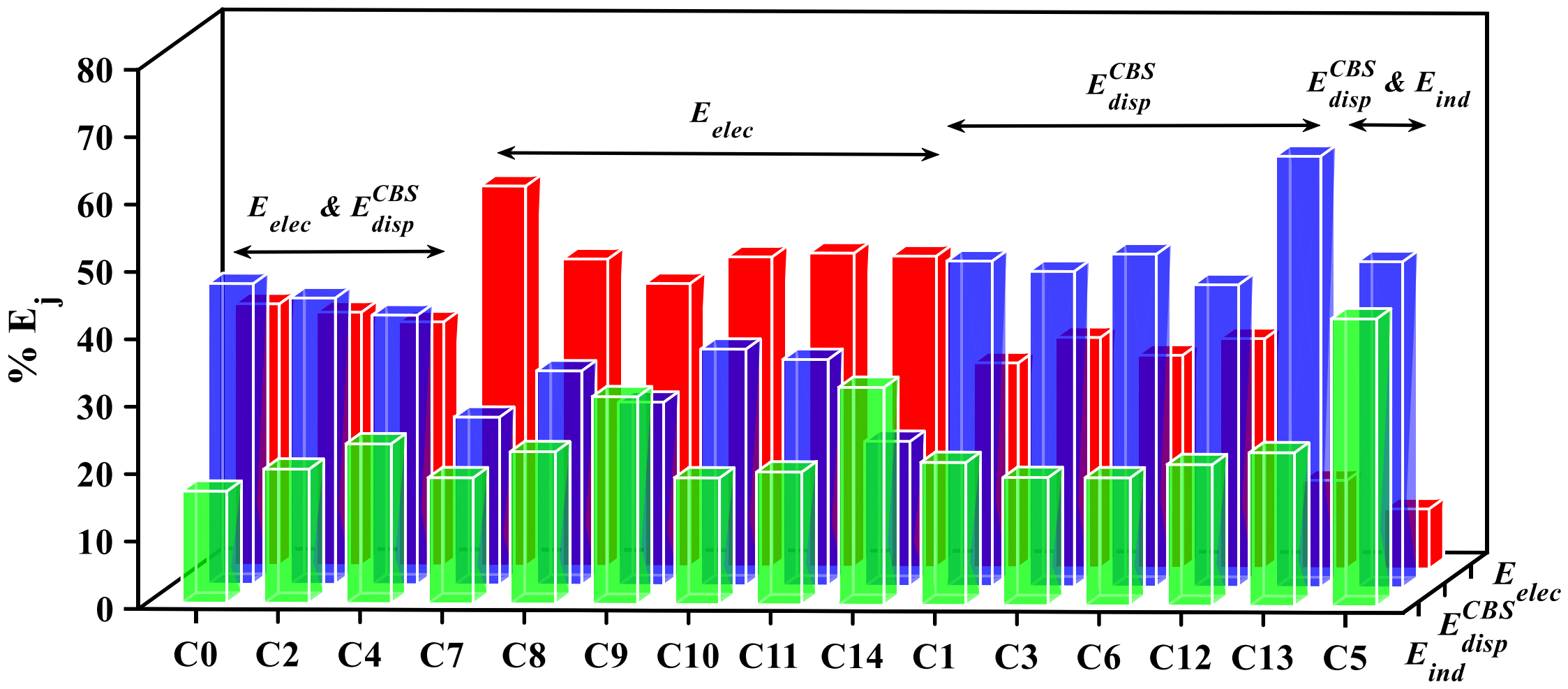

**Fig. 5**. Percentage contributions of electrostatic ($E_{\text{elec}}$), induction ($E_{\text{ind}}$), and dispersion ($E_{\text{disp}}^{\text{CBS}}$) components to the total attractive contribution for structures C0–C14. Here, $E_j$ denotes $E_{\text{elec}}$, $E_{\text{ind}}$, or $E_{\text{disp}}^{\text{CBS}}$. Structures are classified as predominantly electrostatic, predominantly dispersion, mixed electrostatic–dispersion, and mixed dispersion-induction based on their relative contributions with respect to the equal-contribution reference of 33.3%. The dispersion energy was extrapolated to the CBS limit.

### *3.2 Wavefunction analysis of intermolecular interactions*

As discussed in the previous section, the interaction energy decomposition provided insight into the energetic contributions underlying the intermolecular interactions. However, these energetic quantities do not directly reveal the real-space topology of the electron density or the specific interatomic contacts associated with these interactions. Therefore, QTAIM was employed to characterize the topology of the electron density, while NCI analysis was used to complement this topological description by providing a real-space visualization of the intermolecular interactions.

Within the QTAIM framework, bond paths and their corresponding bond critical points (BCPs) are commonly regarded as topological indicators of intermolecular contacts. Nevertheless, the presence of a bond path and its corresponding BCP does not necessarily imply a stabilizing interaction, since unexpected bond paths may arise in geometrically constrained systems as a consequence of spatial confinement rather than genuine attractive forces [70]. Therefore, the reliability of the QTAIM features identified in the present Arg–Tyr systems were assessed in conjunction with complementary energetic and real-space evidence. Specifically, the negative total DFT-SAPT interaction energies indicated that the Arg–Tyr molecular pairs were energetically favorable, while the NCI analysis revealed intermolecular regions consistent with attractive interactions, including van der Waals contributions. The agreement between these energetic and real-space findings provides complementary support for interpreting the observed QTAIM features as indicative of genuine intermolecular contacts, rather than as topological features arising solely from geometric confinement. Therefore, the QTAIM analysis in the present Arg–Tyr systems is supported by complementary energetic and real-space evidence from DFT-SAPT and NCI analyses, providing a more reliable basis for interpreting the observed topological features.

Following the interpretation commonly adopted in previous QTAIM studies, cation–π interactions have been associated with the presence of a bond path and its corresponding BCP between the cationic moiety and the aromatic π system [71-78]. In particular, previous QTAIM studies of guanidinium–aromatic interactions have reported such topological features between the guanidinium group and the carbon atoms of the aromatic ring [25, 79].

Likewise, hydrogen bonds are identified by bond paths and BCPs along D–H···A contacts [80-82], where D and A denote the hydrogen-bond donor and acceptor atoms, respectively, whereas C–H···π and N–H···π interactions are identified by bond paths between the corresponding hydrogen atoms and the carbon atoms of the aromatic ring [83-86].

Based on these criteria, QTAIM analysis confirms the presence of cation–π interactions between the nitrogen atoms of the guanidinium group and the carbon atoms of the aromatic ring, hydrogen bonds (N–H···O, O–H···O, C–H···O, and C–H···N), π-related interactions (C–H···π and N–H···π), as well as other H···H, N···O, and C–H···C interactions in the investigated structures.

The corresponding bond paths, BCPs, and NCI isosurfaces are shown in Fig. 6. Besides the identified BCPs, other topological critical points, namely ring critical points (RCPs) and cage critical points (CCPs), were also observed in the investigated structures. Their occurrence and spatial distribution are clearly illustrated in Fig. S4.

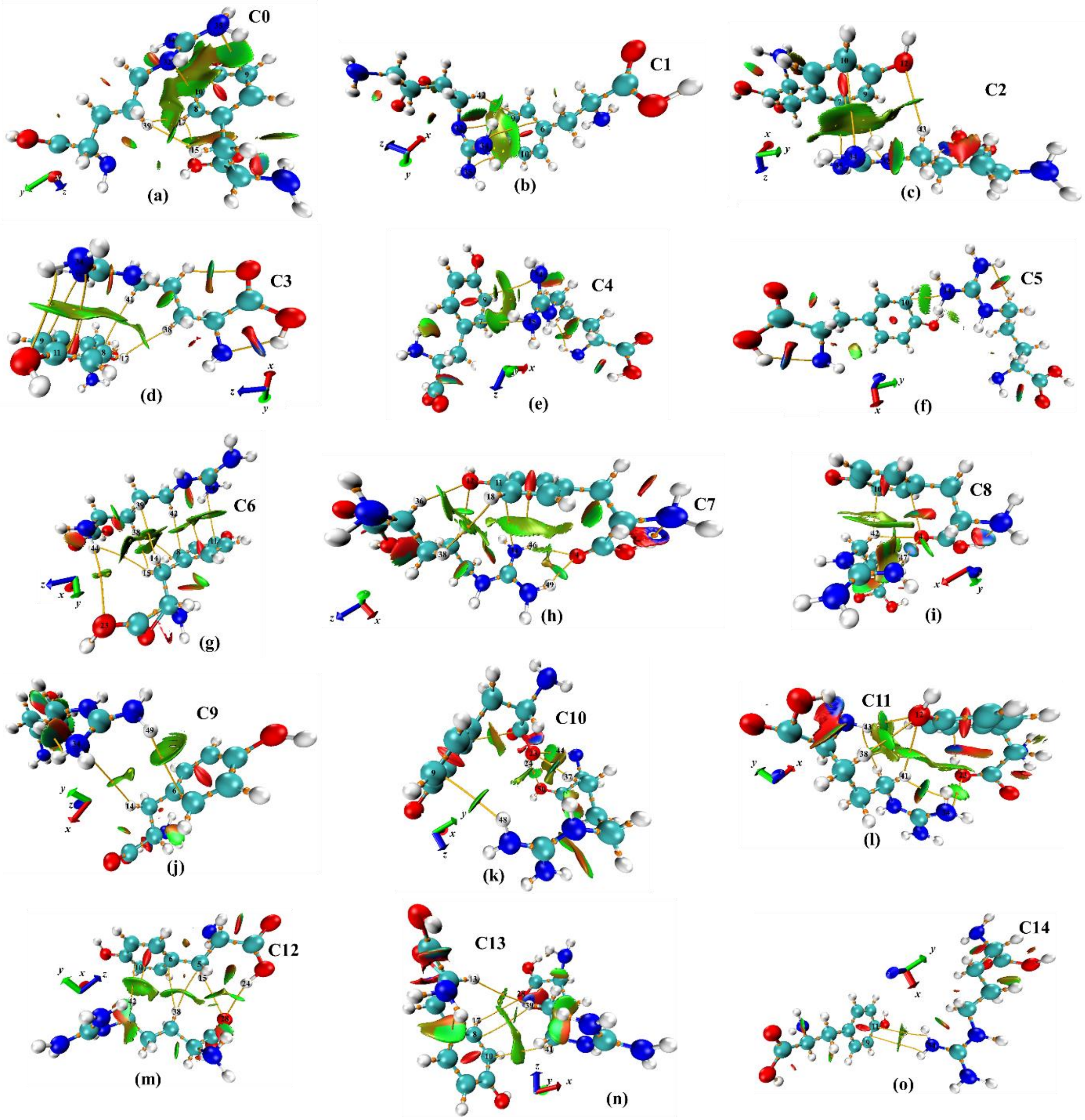

**Fig. 6.** NCI isosurfaces (isovalue = 0.6 a.u.) for structures C0–C14, together with the corresponding bond paths (orange lines) and critical points. Bond, ring, and cage critical points are represented by orange, yellow, and green spheres, respectively. The NCI isosurfaces are colored according to the sign $(\lambda_2)\,\rho$ scale shown in Fig. S5. Cyan, red, blue, and white spheres represent carbon, oxygen, nitrogen, and hydrogen atoms, respectively.

The number and distribution of bond paths vary considerably among the investigated structures. Structures C0–C7 and C14 exhibit cation–π interactions together with various additional intermolecular interactions. In C0, multiple cation–π interactions are accompanied by H···H interactions. C1 contains multiple cation–π interactions together with a C–H···π interaction, whereas C2 exhibits multiple cation–π interactions accompanied by a C–H···O interaction. Structure C3 contains two cation–π interactions together with C–H···π, N–H···O, and H···H interactions.

In C6, the cation–π interaction coexists with C–H···π interactions, one hydrogen bond, and several H···H interactions, whereas C7 is further stabilized by two bifurcated hydrogen bonds (one oxygen atom interacting simultaneously with two hydrogen atoms) and one H···H interaction. In contrast, C4, C5, and C14 are stabilized only by cation–π interactions, with two such interactions in C4 and C14 and one in C5. No bond path or corresponding BCP is associated with the cation–π interaction in structures C8–C13; their stabilization instead arises mainly from hydrogen bonds, C–H···π and N–H···π interactions, along with other contacts. For example, C8 contains one bifurcated hydrogen bond and one C–H···π interaction despite the absence of cation–π bond paths and the corresponding BCPs.

Since all structures were initially selected according to geometric criteria reported in the literature for identifying cation–π interactions, the absence of the corresponding topological signature in several geometrically favorable configurations required further investigation. To clarify this behavior, local geometric descriptors, including the N···C distance ($d$) and two angular parameters ($\tilde{\theta}_1$ and $\tilde{\theta}_2$), were introduced (Fig. 2(b) and Table S2). Cation–π bond paths and the corresponding BCPs are observed only for N···C pairs characterized by relatively small values of these descriptors.

In most structures, each nitrogen atom forms a single bond path and the corresponding BCP with one carbon atom, whereas in C14, a single nitrogen atom simultaneously forms bond paths and corresponding BCPs with two carbon atoms.

The interacting carbon atoms generally correspond to those with the lowest local descriptor values within the aromatic ring, particularly in terms of shorter distances and lower $\tilde{\theta}_1$ values.

Although the N⋯C pairs connected by cation–π bond paths generally fall within a characteristic range of these geometric descriptors ($2.99 \leq d \leq 4.22$, $0.86 \leq \tilde{\theta}_1 \leq 35.56$, and $3.81 \leq \tilde{\theta}_2 \leq 90.96$)**,** several exceptions are observed in which geometrically comparable—or even more favorable—N⋯C pairs do not exhibit a bond path and the corresponding BCP (Table S2). Analysis of the electron density gradient vector fields shows that, in these cases, the gradient trajectories approach the interatomic region but bend near the interatomic surface and remain confined within their respective atomic basins instead of converging toward a BCP [87]. Consequently, no bond path is established despite the relatively short N⋯C distances. Representative examples are shown in Fig. 7. Panel (a) illustrates the $N_{32}$⋯$C_{10}$ pair in C3, where no bond path or the corresponding BCP associated with the cation–π interaction is observed. In contrast, panels (b) and (c) show representative cases in which the gradient vectors converge toward a BCP, giving rise to the cation–π bond path highlighted by the green dashed line. Additional examples of N⋯C pairs that do not exhibit a cation–π bond path are presented in Figs. S9, and S11-S16. For completeness, the gradient vector fields for all intermolecular interactions identified in the investigated structures are provided in Figs. S6–S19. These results demonstrate the importance of the underlying electron density topology in establishing a cation–π bond path and the corresponding critical point.

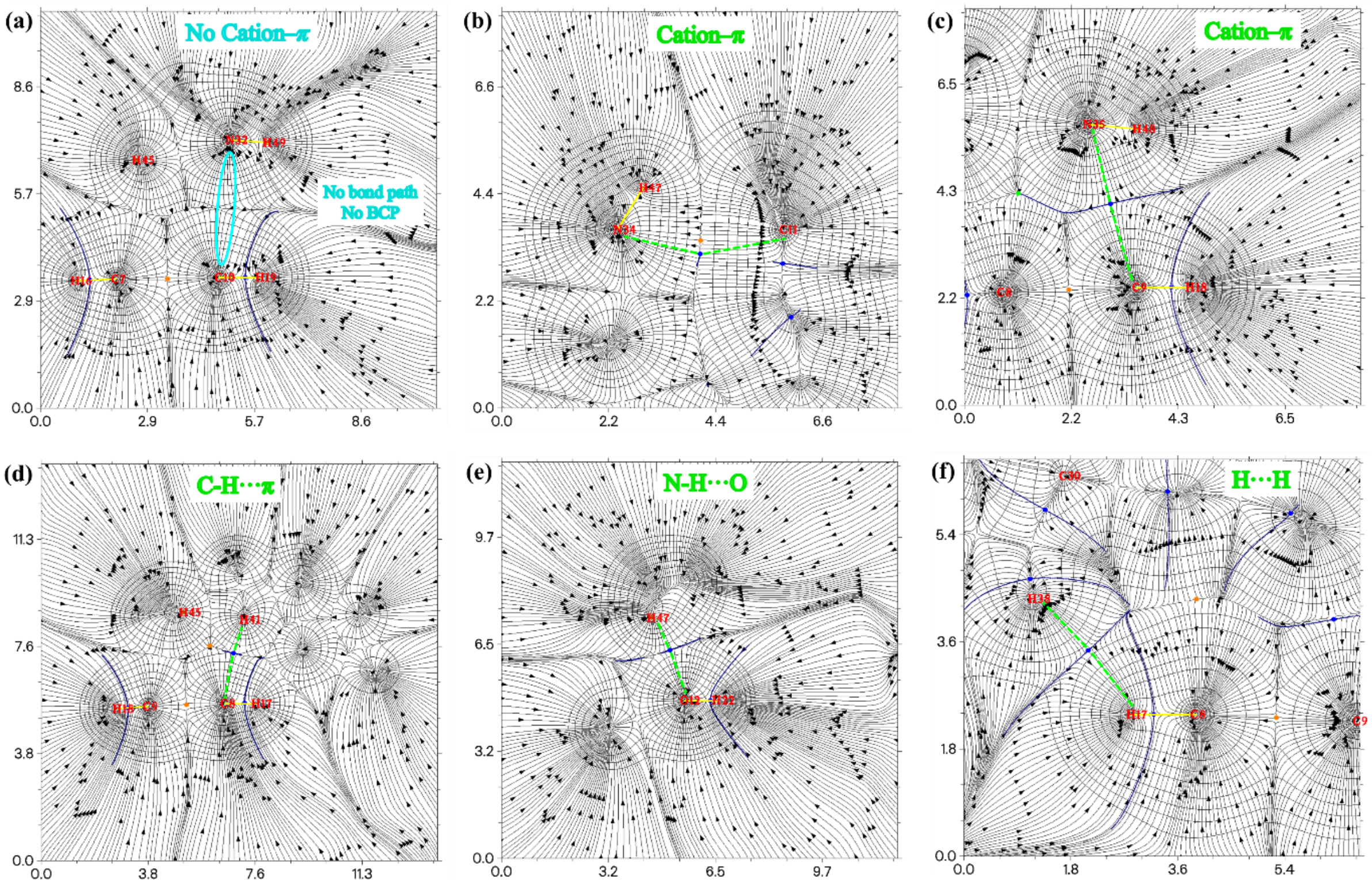

**Fig. 7.** Electron density contour map and gradient vector field in a plane containing the atoms involved in the characteristic intermolecular interaction of structure C3. Black arrowed lines denote gradient paths. Dark-blue, orange, and green dots indicate BCPs, RCPs, and CCPs, respectively. Dark-blue curves represent interatomic surfaces (atomic basin boundaries), and the yellow line denotes the atomic bond. The bond path is schematically highlighted by a green dashed line, while regions lacking a BCP and the corresponding bond path for the cation–π interaction are marked by light-blue ellipses. Length unit: Å.

Fig. 8 provides a graphical summary of the QTAIM topological properties of the identified intermolecular interactions, whereas the complete numerical data are reported in Table S3.

Except for one hydrogen bond, all interactions exhibit positive values of $\nabla^2\rho(r)$ and $\mathrm{H}(r)$ [88], together with $-\mathrm{G}(r)/\mathrm{V}(r) > 1.0$ [89], consistent with their closed-shell, noncovalent character. According to the QTAIM criteria proposed by Popelier [90] and later refined by Lipkowski [91] and co-workers, most D–H···A contacts satisfy the characteristic topological features of conventional hydrogen bonds. The only exception is the $H_{44}\cdots O_{23}$ pair in C6 (N–H···O). Although a bond path and the corresponding BCP are present, its $\rho(r)$ and $\nabla^2\rho(r)$ values fall outside the characteristic hydrogen-bond range. This assignment is further supported by its relatively long

H···O distance (3.58 Å) and non-linear N–H···O angle (137.63°), indicating that the contact is better described as a very weak hydrogen bond like interaction. According to the classification of Rozas et al. [92], nearly all hydrogen bonds are weak, whereas the $H_{47}\cdots O_4$ pair in C8 is classified as moderate, exhibiting positive $\nabla^2\rho(r)$, negative $H(r)$, and $0.5<-G(r)/V(r)<1.0$, indicative of a partial covalent contribution.

The electron density at the BCP ($\rho_{BCP}$) provides an additional measure of interaction strength. Among the cation–π interactions, the $N_{35}\cdots C_9$ pair in C0 exhibits the largest $\rho_{BCP}$. Likewise, the highest $\rho_{BCP}$ values for the N–H···O hydrogen bond, C–H···π, and N–H···π interactions are found for the $H_4\cdots O_{47}$ pair in C8, the $H_{42}\cdots C_{10}$ pair in C8, and the $H_{48}\cdots C_9$ pair in C10, respectively. The ellipticity ($\epsilon$) values at the BCPs provide additional information on the anisotropy of the electron density.

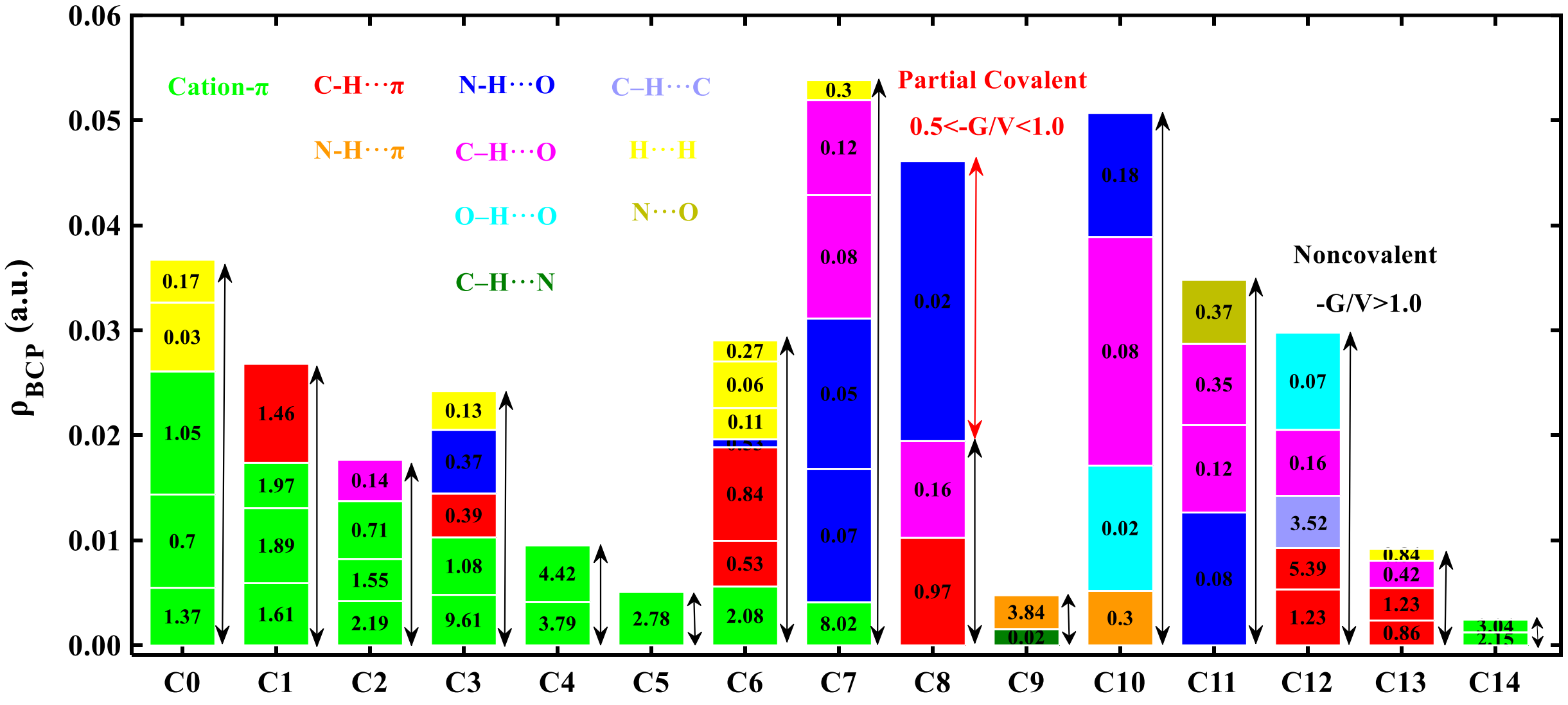

**Fig. 8.** Stacked-column plot of the electron density at the bond critical points ($\rho_{BCP}$) for the identified intermolecular interactions in structures C0–C14. Rectangle colors denote the interaction types, as indicated by the color-coded legend. The number inside each rectangle represents the ellipticity ($\epsilon$) at the corresponding BCP. Black double-headed arrows indicate interactions with $-G(r)/V(r) > 1.0$, characteristic of closed-shell (noncovalent) interactions, whereas red double-headed arrows denote interactions with $0.5 < -G(r)/V(r) < 1.0$, indicating interactions with partial covalent character.

It measures the preferential accumulation of electron density in a plane containing the bond path and is defined by the relationship between the two negative curvatures perpendicular to the bond path. Consequently, higher ellipticity values indicate a greater deviation of the electron density from axial symmetry around the bond path.

As shown in Fig. 8 and detailed in Table S3, the ellipticity of the cation–π interactions ranges from 0.70 for the $N_{34}\cdots C_{10}$ pair in C0 to 9.60 for the $N_{34}\cdots C_{11}$ pair in C3. The C–H···π interactions exhibit ellipticity values ranging from 0.39 for the $H_{41}\cdots C_8$ pair in C3 to 5.39 for the $H_{42}\cdots C_{10}$ pair in C12, whereas the N–H···π interactions show values ranging from 0.30 for the $H_{48}\cdots C_9$ pair in C10 to 3.84 for the $H_{49}\cdots C_6$ pair in C9. For hydrogen bonds, $\epsilon$ ranges from 0.02 to 0.53. In comparison, the H···H contacts display $\epsilon$ values ranging from 0.03 to 0.84, whereas the N···O and C–H···C interactions exhibit $\epsilon$ values of 0.37 and 3.52, respectively.

The stability of a bond path cannot be assessed from the ellipticity alone. Instead, it should be evaluated by considering three topological descriptors: the ellipticity at the BCP, the distance between the BCP and its associated RCP, $d_{\mathrm{BCP-RCP}}$, and the difference between the electron densities at the BCP ($\rho_{BCP}$) and the corresponding RCP ($\rho_{RCP}$).

Previous QTAIM studies have shown that high ellipticity, together with a short $d_{\mathrm{BCP-RCP}}$ and equal or nearly equal electron densities at the BCP and RCP, is characteristic of topologically unstable bond critical points approaching BCP–RCP coalescence. Such features generally arise in regions of low and nearly flat electron density, where even a slight geometrical perturbation may induce the coalescence of the BCP and RCP and the disappearance of the corresponding bond path [73, 93-97].

As summarized in Table S4, the majority of the identified intermolecular interactions exhibit relatively large $d_{\mathrm{BCP-RCP}}$ values and clear differences between $\rho_{BCP}$ and $\rho_{RCP}$, regardless of whether the corresponding ellipticity values are low or high. These observations indicate that large ellipticity values alone are insufficient to infer topological instability. Instead, the combined consideration of $d_{\mathrm{BCP-RCP}}$, the difference between $\rho_{BCP}$ and $\rho_{RCP}$, and the ellipticity suggests that most bond paths remain topologically stable.

In contrast, only five cation–π interactions (in C1, C2, C3, and C14; Fig. 9(a, b, c, e)) and one C–H···C interaction (C12; Fig. 9(d)) simultaneously satisfy the three topological descriptors, namely relatively short $d_{\mathrm{BCP-RCP}}$ (0.25–0.46 Å for the cation–π interactions and 0.11 Å for the C–H···C interaction), nearly identical electron densities at the BCP and RCP (with differences on the order of $10^{-5}$–$10^{-6}$ a.u.), and $\epsilon > 1$. The combination of these characteristics suggests that these bond critical points are topologically less stable and more likely to undergo BCP–RCP coalescence upon small geometrical perturbations.

Among them, the C–H···C interaction in C12, with a BCP–RCP distance of 0.11 Å, exhibits the strongest indication of proximity to the coalescence regime reported in previous QTAIM studies [73, 94-97].

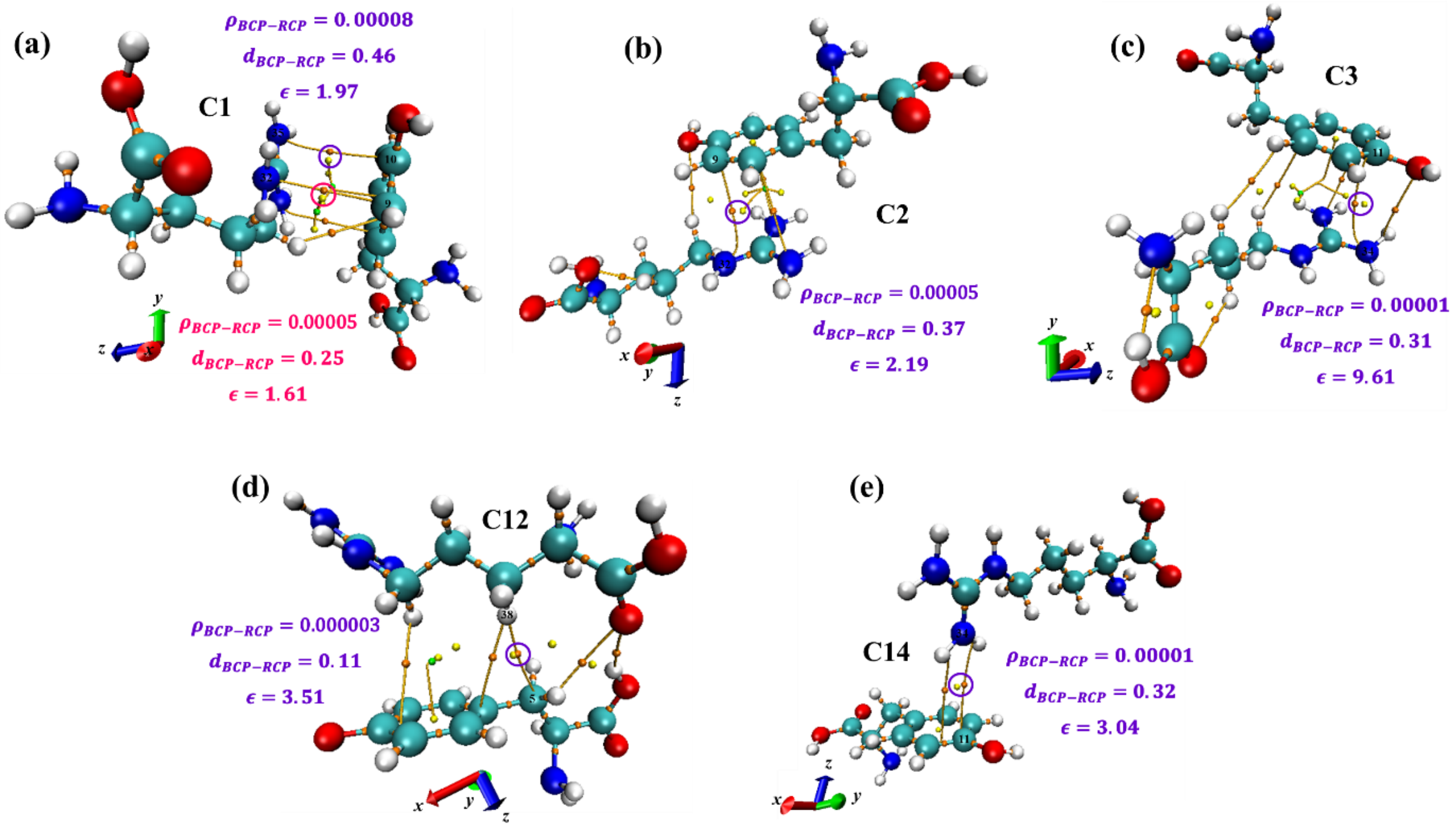

**Fig. 9.** Bond paths (orange lines), BCPs (orange spheres), and RCPs (yellow spheres) identified for structures C1, C2, C3, C12, and C14. The circled regions highlight interactions characterized by a short BCP–RCP distance ($d_{\mathrm{BCP-RCP}}$), nearly identical electron densities at the BCP and RCP (with differences on the order of $10^{-5}$–$10^{-6}$ a.u.; $\rho_{BCP-RCP}$), and high ellipticity ($\epsilon$), indicating topological features close to a fold catastrophe. For each highlighted interaction, the $\epsilon$, $d_{\mathrm{BCP-RCP}}$(Å), and $\rho_{BCP-RCP}$(a.u.) are reported. Cyan, red, blue, and white spheres represent carbon, oxygen, nitrogen, and hydrogen atoms, respectively.

The NCI analysis supports the QTAIM results by providing a complementary real-space description of the interactions. As shown in Fig. 6, weak attractive interactions are characterized by green isosurfaces, whereas the N–H···O hydrogen bond involving the $H_{47}$···$O_4$ pair in C8 displays a light-blue isosurface, consistent with a moderate hydrogen bond. The excellent agreement between the QTAIM topology and NCI isosurfaces provides a consistent picture of the intermolecular interactions in the investigated structures.

The electronic origin of the intermolecular interactions was further analyzed using NBO analysis. The second-order perturbation energies ($E^{(2)}$) are summarized in Table S5, where higher values correspond to stronger donor–acceptor interactions and enhanced electron delocalization. The

cation–π interactions are primarily stabilized by electron donation from the C–C bonding orbitals of the aromatic ring to the unoccupied lone-valence orbital of the guanidinium central C atom and the N–C antibonding orbitals of the guanidinium group (BD $C_m$–$C_n$ → LV $C_{33}$ and BD $C_m$–$C_n$ → BD* $N_x$–$C_{33}$, where $m$, $n$, and $x$ denote the corresponding atomic indices), whereas back-donation from nitrogen lone-pairs of the guanidinium group to the C–C antibonding orbitals is considerably weaker. These donor–acceptor interactions are predominantly observed in stacked and nearly stacked configurations, whereas they become negligible in tilted T-shaped and T-shaped configurations.

In contrast, hydrogen bonds are characterized predominantly by charge transfer from oxygen lone-pair and C-O bonding orbitals of Try to the N–H antibonding orbitals of the guanidinium group. Likewise, the C–H···π interactions are mainly stabilized by electron donation from the C–C bonding orbitals of the aromatic ring to the Rydberg orbitals of hydrogen atoms and the C–H antibonding orbitals of Arg. Comparison of the $\Delta Q_{CT}$ values (Eq. (S7), Table S5) shows that the $N_{32}$···$C_9$ pair in C2 exhibits the largest net charge transfer among the cation–π interactions. Similarly, the $N_{47}$···$O_4$ pair in C8 and the $H_{42}$···$C_8$ pair in C6 display the largest $\Delta Q_{CT}$ values among the hydrogen-bond and C–H···π interactions, respectively. In contrast, the N–H···π, H···H, and C–H···C interactions exhibit the smallest $\Delta Q_{CT}$ values, consistent with their comparatively low $E^{(2)}$ stabilization energies. Also, some interactions exhibited no charge transfer.

### *3.3 Wavefunction analyses shed light on DFT-SAPT energy components*

Finally, the QTAIM, NCI, and ESP analyses provide a consistent real-space interpretation of the DFT-SAPT interaction energy decomposition. Structures in which dispersion contributions predominate (C1, C3, C6, C12, and C13) exhibit extended intermolecular contact regions, giving rise to broad green NCI isosurfaces characteristic of van der Waals stabilization.

In contrast, structures C7–C11 and C14, which exhibit predominantly electrostatic contributions, show pronounced electrostatic complementarity in the ESP maps.

These structures have tilted T-shaped or T-shaped configurations, with the positively polarized region of the guanidinium group oriented toward the negatively polarized region of the aromatic ring, as shown in Fig. 10. This orientation provides a favorable arrangement for electrostatic attraction. An exception is C5, in which the guanidinium group is oriented toward the C–H edge rather than the electron-rich π face of the aromatic ring.

Consequently, interaction with the relatively electron-deficient aromatic hydrogen atoms gives rise to a slightly repulsive electrostatic contribution. The overall stabilization originates primarily from the dispersion and induction terms, with the cation–π interaction being the only stabilizing contact identified. The QTAIM results further support this interpretation. Consistent with the correlation between interaction strength and $\rho_{\mathrm{BCP}}$, among the structures studied, C7 is the most stable, featuring five intermolecular interactions with relatively large $\rho_{\mathrm{BCP}}$ values ($\sim 10^{-2}$ a.u.), whereas C5 is the least stable, exhibiting only a single cation–π interaction with a significantly smaller $\rho_{\mathrm{BCP}}$ value.

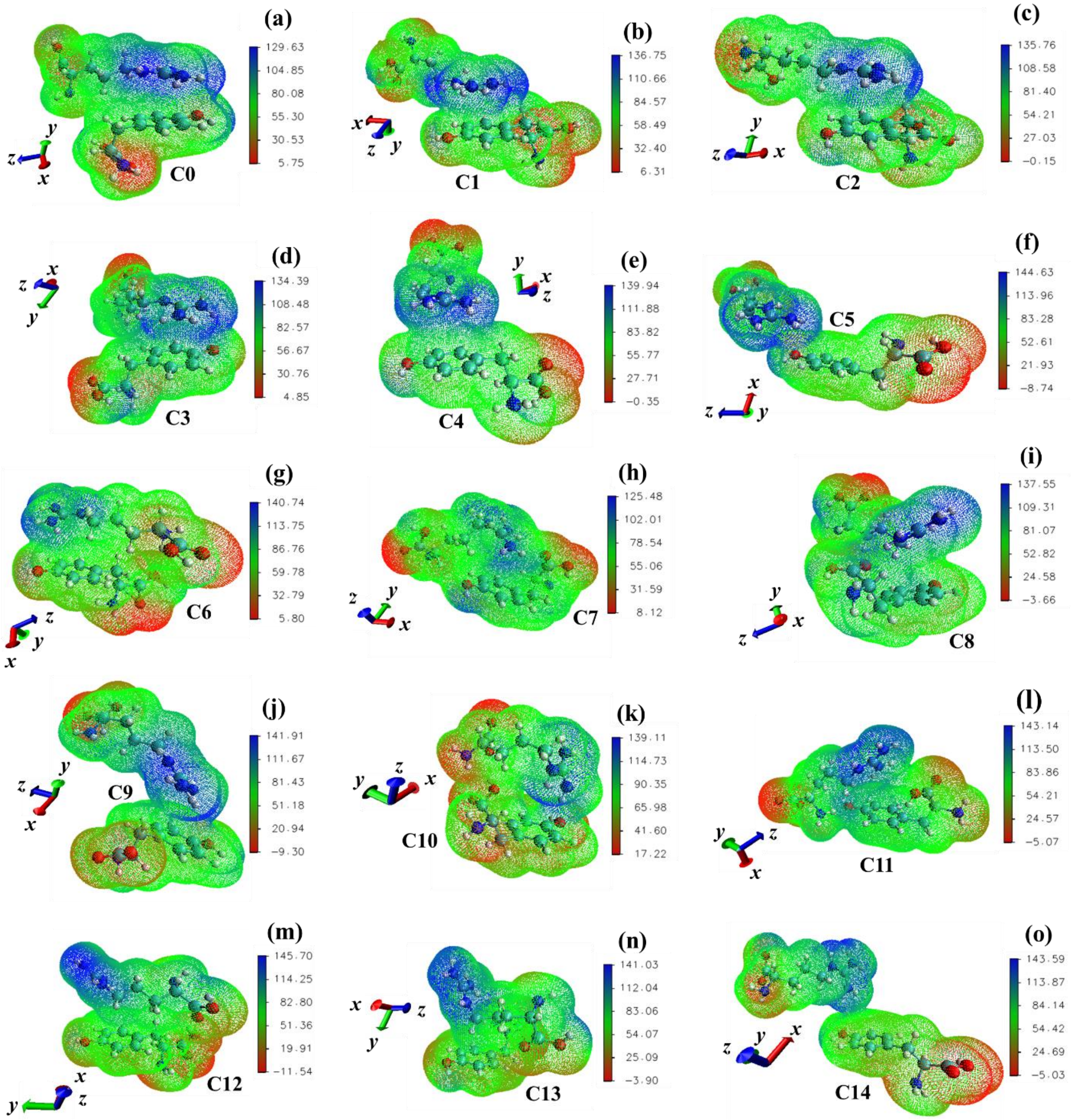

**Fig. 10.** Electrostatic potential (ESP) maps (kcal $mol^{-1}$) on the van der Waals surfaces for structures C0–C14. Red and blue regions correspond to negative and positive electrostatic potential values, respectively.

## *3.4 DD-SIMCA modeling*

### *3.4.1 Definition of the classification problem and data structure*

As discussed in the preceding sections, geometric criteria reported in the literature were first applied to identify potential Arg-Tyr cation–π interactions, yielding 3192 candidate pairs.

Clustering of these pairs resulted in fifteen clusters, from which one representative structure was selected for quantum-chemical characterization.

The calculations showed that only 9 of the 15 selected structures exhibited both a bond path and a BCP consistent with a cation–π interaction, indicating that 40% of the structures identified using geometric criteria reported in the literature did not, in fact, correspond to cation–π interactions.

These results highlighted the need to refine these geometric parameters for identifying cation–π interactions.

Accordingly, based on the quantum-chemically characterized structures, local geometric descriptors were defined to capture the structural features associated with the identified cation–π interactions and were subsequently used to develop a predictive model. To provide a structure-independent external target evaluation, five additional parent structures were randomly selected, one from each of the highly populated clusters 2, 4, 6, 9, and 13, and subjected to QTAIM analysis. These structures were not used for calibration of the DD-SIMCA model. QTAIM analysis identified five external target N···C pairs across the selected structures.

In total, twenty structures were investigated, and 18 pairs were considered for each structure, corresponding to the 18 possible N···C pairs formed by the three nitrogen atoms of the guanidinium group and the six carbon atoms of the aromatic ring. This resulted in a total of 360 N···C pairs. Quantum-chemical calculations were performed for each structure to determine whether a cation–π interaction was present. Each N···C pair was characterized by three local geometric descriptors: the N···C distance ($d$) and two angular parameters, $\tilde{\theta}_1$ and $\tilde{\theta}_2$ (Fig. 2(b) and Table S2). The predictor data were therefore arranged as a matrix with 360 rows and 3 columns, in which each row represented a single N···C pair.

QTAIM analysis guided the refinement of the local geometric descriptors associated with cation–π interactions and provided the reference assignments of the N⋯C pairs as target and non-target pairs for the DD-SIMCA model, with the reliability of the QTAIM findings having been established through the complementary energetic and real-space evidence presented in the preceding analyses.

On this basis, 23 N⋯C pairs were assigned to the target class (cation-π interaction present), whereas the remaining 337 N⋯C pairs formed the non-target group (cation-π interaction absent). Across the 360 N⋯C pairs, the three local geometric descriptors spanned the following ranges: 2.99–7.98 Å for $d$, 0.69–70.65° for $\tilde{\theta}_1$, and 0.49–90.96° for $\tilde{\theta}_2$. The corresponding pairwise scatter plots (Fig. S20) illustrate the distribution of these pairs across the descriptor space.

The purpose of the machine-learning analysis was to convert these quantum-chemical assignments into a geometry-based classification rule. More specifically, the model was intended to predict whether an N⋯C pair, described only by its distance and two angular coordinates was consistent with the formation of a cation-π interaction within the molecular and pair domain represented by the investigated data.

The role of DD-SIMCA in the present study differs from its conventional use in authentication. In authentication, the target class is generally modeled from independent experimental samples representing the natural variation of an authentic population. In the present study, the target objects are theoretically characterized local configurations derived from representative parent structures selected to span the geometric diversity of a predefined candidate domain. The purpose of the model is therefore not to estimate the natural population distribution of Arg–Tyr interactions in proteins. Rather, it is to map the low-dimensional geometric region associated with the adopted

QTAIM-based target criterion within the investigated pair domain. This design-domain interpretation defines the applicability domain of the present model.

### *3.4.2 Model construction*

Of the 23 target N···C pairs, 18 pairs obtained from the original representative parent structures were used for model calibration. The remaining five target pairs, originating from five additional parent structures not used for calibration, were reserved as a structure-independent external target set. Thus, no parent structure contributed target pairs to both the calibration and external target sets.

Because the model contained only three local geometric descriptors, the meaningful model-complexity choices were restricted to one or two principal components. Retaining all three components would reproduce the complete three-variable predictor space and leave no residual subspace for estimating the orthogonal distance required by the DD-SIMCA decision rule. Model complexity was therefore assessed by comparing one- and two-PC models using the calibration data. The two-PC model explained more than 95% of the variance in the target calibration data, whereas the one-PC model did not provide adequate target-class sensitivity. Two PCs were therefore selected before the model was applied to the independent external target pairs.

The three variables were mean-centered without autoscaling. The final model was constructed using two principal components, a chi-square acceptance area, classical parameter estimation, and a type I error level of $\alpha = 0.01$. The outlier significance level was set to $\gamma = 0.01$.

All 18 N···C training pairs were located within the regular acceptance boundary, and no extreme objects or outliers were detected. The apparent training sensitivity was therefore 100%. The five held-out target N···C pairs were then projected onto the established model.

The five structure-independent external target pairs were subsequently projected onto the established model without model refitting or modification of the acceptance boundary. All five external target pairs were accepted by the target-class model, corresponding to an observed external target acceptance rate of

$$\mathrm{TAR}_{\mathrm{external}} = \frac{5}{5} \times 100 = 100\% \tag{2}$$

Because the external target set contained only five pairs, this result is reported descriptively as five accepted pairs out of five. It provides preliminary evidence that the target domain represented by the calibration pairs extends to the five independently selected parent structures, but it is not interpreted as a precise population-level estimate of sensitivity.

### *3.4.3 Evaluation using non-target pairs*

The ability of the model to reject N⋯C pairs without a quantum-chemically confirmed cation-π interaction was evaluated using all 337 non-target pairs. For computational evaluation, these objects were introduced into the model. Of the 337 non-target pairs, 261 were correctly rejected as non-members of the target class, resulting in an object-level specificity of

$$\mathrm{SPC} = \frac{261}{337} \times 100 = 77.4\%. \tag{3}$$

The remaining 76 non-target pairs were located within the DD-SIMCA acceptance region and were therefore incorrectly accepted as target-class members. The corresponding false-acceptance rate was

$$\mathrm{FAR} = \frac{76}{337} \times 100 = 22.6\%. \tag{4}$$

The non-target pairs were not used for the construction of the target-class model. However, because multiple N⋯C pairs originated from the same parent structures, the 337 non-target pairs should not be interpreted as 337 independent molecular structures. Accordingly, the specificity and false-acceptance rate reported here describe object-level performance within the investigated pair domain and are not presented as population-level estimates of performance across independent protein structures.

Within the investigated dataset, all target calibration pairs and all five structure-independent external target pairs were accepted by the model. Partial overlap nevertheless remained between the target and non-target groups in the space defined by the three local geometric descriptors, resulting in the acceptance of 76 non-target pairs as target-like.

Some pairs that did not meet the quantum-chemical criterion for a cation-π interaction nevertheless had distance-angle combinations similar to those observed for the target pairs.

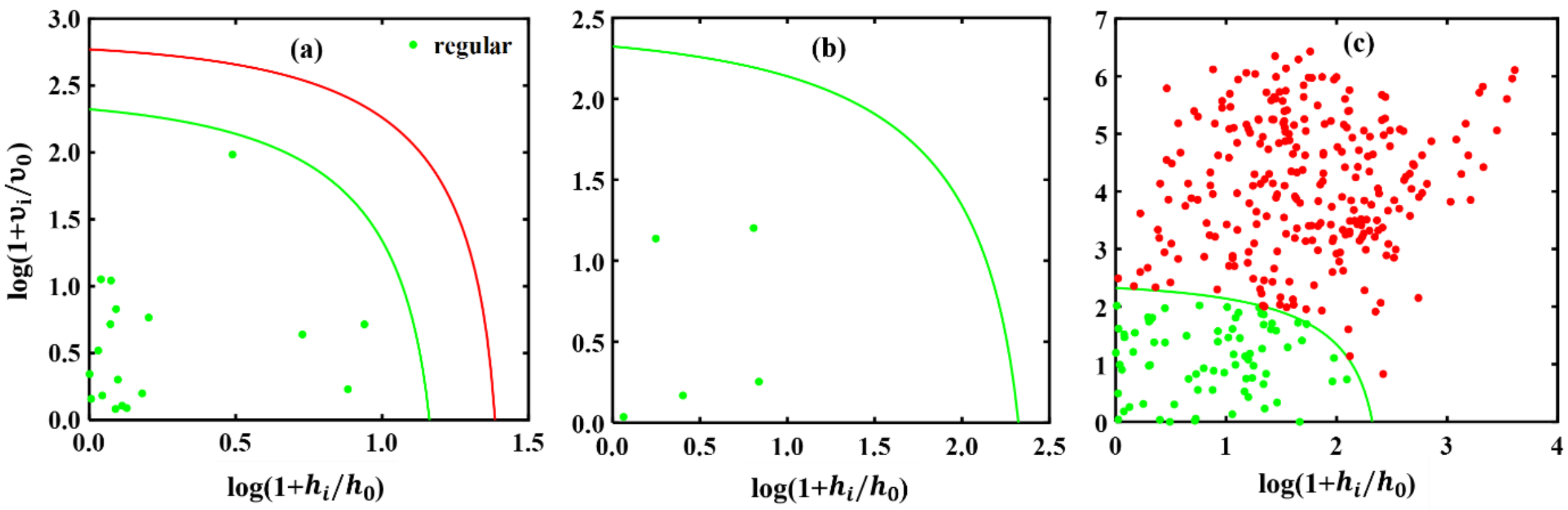

**Fig. 11.** DD-SIMCA acceptance plots for (a) the 18 target N⋯C pairs used for model calibration, (b) the five external target pairs originating from five parent structures not used for calibration, and (c) the 337 non-target pairs. Green and red points denote pairs accepted and rejected by the target-class model, respectively. The inner and outer curves represent the regular acceptance and outlier boundaries. The five external target pairs were projected onto the established model without refitting.

Importantly, detailed examination of the apparent false predictions revealed that they arise from two distinct factors: spatial constraints associated with the relative orientation of the interacting groups and competition with other favorable interactions in the local environment. As discussed in the preceding sections, cation–π interactions are identified by the presence of a bond path and corresponding BCP between nitrogen atoms of the guanidinium group and carbon atoms of the aromatic ring. The effect of spatial constraints can be illustrated by considering the different relative orientations of the two groups. In stacked configurations, the spatial orientation of the two groups allows all three nitrogen atoms to interact with carbon atoms, with each nitrogen atom interacting with one carbon atom, resulting in three simultaneous interactions (structures C0–C2). With increasing relative angle, the two groups form nearly stacked configurations, where the spatial overlap becomes more restricted, such that only two of the three nitrogen atoms interact with carbon atoms, with each nitrogen atom interacting with one carbon atom (structures C3 and C4). At a still larger relative angle, as in structure C5, the two groups form a slipped-stacked configuration, in which they remain approximately stacked but are laterally displaced relative to each other, resulting in only one interaction between a nitrogen and a carbon atom. With further increase in the relative angle, the two groups become increasingly tilted toward a T-shaped configuration, as observed in structures C6 and C7, where only one nitrogen atom interacts with one carbon atom. In the T-shaped structure C14, a single nitrogen atom simultaneously interacts with two carbon atoms, resulting in two interactions.

Thus, although the distances and angular parameters of the individual N···C pairs may fall within the locally favorable geometric region identified by the machine-learning model, the relative three-dimensional orientation of the two groups can prevent all geometrically favorable pairs from being simultaneously realized.

A further limitation is observed in some structures in which a single interaction is spatially feasible. In these cases, competition with other favorable interactions, such as a hydrogen bond, an N–H···π interaction, or an N···O interaction, can favor alternative interactions and prevent the formation of the cation–π interaction (structures C8–C11). Consequently, these structures exhibit local geometric descriptors similar to those of structures containing cation–π interactions and are therefore classified within the interaction region by the machine-learning model. However, the local geometric descriptors do not account for the relative spatial orientation of the interacting groups or competition among alternative interactions. These factors can therefore prevent interactions from forming in N···C pairs that the model predicted to fall within the interaction region based on their geometric descriptors.

### *3.4.4 Interpretation of the full distance (FD)*

In addition to the binary classification decision, the FD provides a continuous measure of conformity with the modeled target class. It combines the variation of an object within the target-class PCA subspace and its residual deviation from that subspace. Consequently, a smaller FD indicates greater conformity to the target class, whereas values approaching the acceptance limit represent borderline cases. Objects with values exceeding the acceptance limit show insufficient conformity to the target-class model [67].

As shown in Fig. 12, N···C pairs with $FD \leq 9.1293$ fall within the target acceptance region and are therefore classified as cation–π interaction candidates by the model. However, some pairs within this region represent exceptions in which the cation–π interaction is not realized because of the relative spatial orientation of the interacting groups or competition with alternative favorable interactions. These cases highlight the need to consider structural factors beyond the local geometric descriptors used by the present model. Incorporating such cases and additional structural descriptors into the training set could further improve the model's ability to distinguish these exceptions and provide more reliable predictions of cation–π interactions.

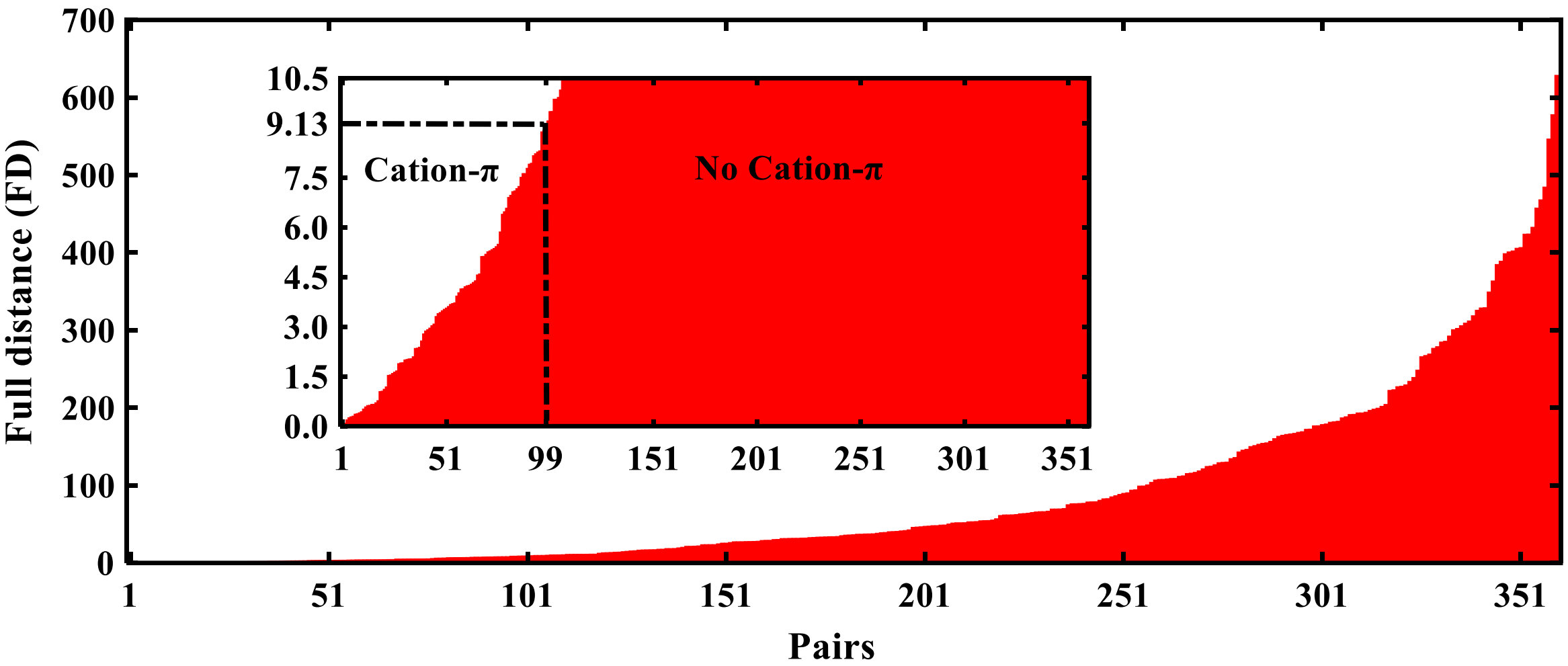

**Fig. 12.** Full distance (FD) values for the 360 N···C pairs, ordered by increasing FD. The horizontal dashed line indicates the DD-SIMCA acceptance limit at a=0.01. Objects below and above this limit were accepted and rejected by the target-class model, respectively.

# 4. Conclusions

A curated set of high-resolution protein structures was examined to identify Arg–Tyr pairs satisfying geometric criteria for cation–π interactions reported in the literature.

To group the selected geometries according to their similarity and obtain representative structures for quantum-chemical calculations, an energy-based clustering procedure was employed. Conventional K-means clustering based solely on the geometric parameters did not produce clusters with sufficiently similar geometric characteristics. Therefore, a subset of structures was randomly selected to span the range of geometric parameters observed in the full dataset. Approximate interaction energies for this subset were then used to establish initial energy-based clusters, after which the remaining structures were assigned to these clusters according to their Mahalanobis distance. Representative geometries were subsequently selected from the resulting clusters for quantum-chemical calculations.

The representative structures were characterized using DFT-SAPT and complementary wavefunction-based analyses to provide a more detailed assessment of their energetic, topological, and electronic features.

Although the structures were selected based on the geometric criteria for cation–π interactions reported in the literature, not all of them showed a cation–π bond path and its corresponding bond critical point. Other intermolecular interactions were also present in some structures and contributed to their stabilization. These observations indicate that the geometric criteria used for initial identification do not necessarily correspond to a cation–π interaction in the quantum-chemical description, highlighting the need for descriptors that more specifically characterize this interaction.

The analyses enabled the identification of local geometric descriptors associated with the occurrence of the adopted QTAIM topological criterion for N⋯C pairs. These descriptors were subsequently used in a nonconventional quantum-informed application of DD-SIMCA. Rather than modeling the natural variation of an experimentally sampled authentication class, the target domain was defined by theoretically characterized local pairs obtained from deliberately selected representative parent structures.

Because only three input variables were used, the meaningful model-complexity choices were limited to one or two PCs. The selected two-PC model explained more than 95% of the variance in the target calibration data. It accepted all five external target pairs originating from five parent structures not used for calibration and rejected 261 of the 337 non-target pairs. The external result is reported descriptively as five accepted target pairs out of five, whereas the specificity of 77.4% and false-acceptance rate of 22.6% describe object-level performance within the investigated pair domain.

The DD-SIMCA analysis should therefore be regarded as a proof-of-concept one-class domain model rather than as a fully validated classifier for the complete natural diversity of protein environments. Its novelty lies in translating computationally demanding quantum-chemical reference assignments into a rapid geometry-based acceptance domain. The observed overlap between target and non-target pairs also demonstrates that additional structural and environmental descriptors will be required to improve discrimination and extend the applicability domain of the model.

By establishing quantum-chemically informed local geometric descriptors for Arg–Tyr cation–π interactions based on geometries extracted from experimentally determined protein structures and their gas-phase quantum-chemical characterization, the present study provides a foundation for subsequent investigations of solvent and protein-environment effects. Such studies will help determine how these environments influence the geometric and electronic characteristics of the interactions and will be essential for assessing the transferability of the proposed descriptors and DD-SIMCA model to biologically relevant systems.

## Supporting information

Additional details on the computational methods, DFT-SAPT calculations, wavefunction-based analyses, and DD-SIMCA modeling are provided in the supplementary information. The supplementary information also includes Table S1, summarizing the CBS-extrapolated dispersion interaction energies; Table S2, listing the local geometric descriptors of fifteen structures; Table S3, reporting the topological parameters at the identified BCPs of the fifteen structures; Table S4, presenting the topological parameters used to assess bond-path stability in the fifteen structures; and Table S5, reporting the second-order stabilization energies and net charge transfer for the fifteen structures. Fig. S1 shows the K-means clustering of the geometric parameters; Fig. S2 shows the clustering of 300 randomly selected Arg–Tyr pairs based on the estimated interaction energy; Fig. S3 shows the number of members in the fifteen clusters; Fig. S4 shows the corresponding bond paths and identified topological critical points for the fifteen structures; Fig. S5 shows the RDG scatter plots and corresponding isosurfaces for the fifteen structures;Figs. S6–S19 present electron density contour maps and gradient vector fields for the fifteen structures; and Fig. S20 shows pairwise distributions of the 18 calibration target pairs, five external target pairs, and 337 non-target pairs across the three local geometric descriptors.

## CRediT authorship contribution statement

**Mahnaz Rezaei**: Conceptualization, Methodology, Investigation, Software, Data curation, Formal analysis, Validation, Writing—original draft preparation. **Hossein Fazli**: Supervision, Writing—reviewing and editing. **Hamid Abdollahi:** Supervision, Conceptualization, Methodology, Formal analysis, Validation, Project administration, Writing—reviewing and editing.

# Data availability

All data used for the DD-SIMCA modeling are available at:

https://github.com/mahnazrezaei/Cation-pi-interaction